\documentclass[aps,prc,reprint, longbibliography,notitlepage,nofootinbib,nobibnotes,superscriptaddress,amsmath,amssymb,preprintnumbers]{revtex4-2}

\usepackage{graphicx} 
\usepackage{dcolumn}
\usepackage{bm}
\usepackage{amssymb}
\usepackage{adjustbox}  
\usepackage{amsmath,array}
\usepackage{comment}
\usepackage{natbib}
\usepackage{MnSymbol}
\usepackage{caption}
\usepackage{subcaption}
\usepackage[colorlinks=true,linkcolor=blue,citecolor=blue, urlcolor=blue]{hyperref}
\usepackage[capitalise]{cleveref}
\usepackage[usenames,dvipsnames]{color}
\usepackage     [utf8]                  {inputenc}
\usepackage     [T1]                    {fontenc}
\usepackage     [english]               {babel}
\usepackage{epigraph}
\usepackage{etoolbox}
\usepackage{ dsfont }
\usepackage{physics}
\usepackage{float}
\usepackage{xcolor}
\usepackage{siunitx}
\makeatletter
\patchcmd{\epigraph}{\@epitext{#1}}{\itshape\@epitext{#1}}{}{}  
\newcommand*\eqsize{%
\@setfontsize\mysize{9.0}{9.0}
    }
    \usepackage{multirow}
\makeatother

\usepackage{xfrac}
\usepackage{amsmath,amssymb}
\usepackage{esdiff}
\usepackage{commath}
\usepackage{bbm}
\usepackage{braket}
\usepackage{slashed}

\allowdisplaybreaks

\newcommand{\xT}{\mathbf{x}}

\newcommand{\pT}{\mathbf{p}}

\newcommand{\Dipper}{\textsc{McDipper}}

\definecolor{oscar}{RGB}{22, 156, 172}

\definecolor{oscarC}{RGB}{22, 156, 172}

\makeatletter
\renewcommand\@makecaption[2]{%
  \par
  \vskip\abovecaptionskip
  \begingroup
   \small\rmfamily
    \begingroup
     \samepage
     \flushing
     \let\footnote\@footnotemark@gobble
     \@make@capt@title{#1}{#2}\par
    \endgroup
  \endgroup
  \vskip\belowcaptionskip
}
\makeatother

\begin{document}

\date{\today}

\title{Mapping the longitudinal structure of collective dynamics in O+O and Ne+Ne collisions at the LHC}

\author{Oscar Garcia-Montero}
\email{oscarjesus.garcia@usc.es}
\affiliation{Instituto Galego de Física de Altas Enerxías IGFAE, Universidade de Santiago de Compostela, E-15782 Galicia, Spain}

\author{Jie Zhu}
\email{jzhu@physik.uni-bielefeld.de}
\affiliation{Fakult\"at f\"ur Physik, Universit\"at Bielefeld, D-33615 Bielefeld, Germany}
\affiliation{Institute of Particle Physics and Key Laboratory of Quark and Lepton Physics (MOE), Central China Normal University, Wuhan, 430079, China}

\begin{abstract} 

Light ion collisions at the LHC provide a unique opportunity to test the emergence of QGP-like collectivity in systems that are small in transverse size but highly sensitive to nuclear structure. Recent O+O and Ne+Ne measurements have established sizable anisotropic flow and a characteristic enhancement of elliptic flow in central Ne+Ne collisions, suggesting a hydrodynamic response to the intrinsic geometry of ${}^{20}$Ne. However, this interpretation is largely based on midrapidity observables and implicitly assumes that the observed collective response is representative of the light-ion fireball as a whole. Here we test this assumption by performing event-by-event simulations of ${}^{16}$O+${}^{16}$O, and ${}^{20}$Ne+${}^{20}$Ne collisions at $\sqrt{s_{\rm NN}}=5.36$ TeV with the 3D initial-state model \Dipper{} coupled via free streaming to the viscous hydrodynamic model CLVisc, followed by hadronic afterburner SMASH. The \Dipper{} framework combines a $k_\perp$-factorized Color Glass Condensate hybrid approach with ab initio nuclear configurations, allowing us to follow how nuclear geometry is encoded in the longitudinal structure of the final state. By studying rapidity-dependent particle production, mean transverse momentum, anisotropic flow, and flow decorrelations, we extend the comparison between O+O and Ne+Ne collisions to the longitudinal direction. We find that the shape of $v_n(\eta)$ is nearly identical in the two systems, so that the Ne+Ne/O+O differences observed at midrapidity persist over the whole pseudorapidity range, and we provide predictions for the rapidity-odd directed flow and the longitudinal flow decorrelation in light-ion collisions.

\end{abstract}

\maketitle

\section{Introduction}
\label{sec:intro}

Collisions of light nuclei  bridge the gap between small (pp, p+A) and large (A+A) collision systems, offering a controlled setting to study how QGP-like collectivity emerges as the system size decreases~\cite{Schenke:2022zkw,Mazeliauskas:2026pqy}.
The 2025 LHC light-ion run has provided the first O+O and Ne+Ne collisions at $\sqrt{s_{\rm NN}}=5.36$~TeV, and a wealth of measurements on the bulk properties,  collective flow and hard probes has been reported since then~\cite{ALICE:2025luc,ATLAS:2025nnt,CMS:2025tga,ATLAS:2026zgq,CMS:2026sai,ALICE:2026cpi,CMS:2026aie,CMS:2025bta,ALICE:2026zck}. In particular, an enhancement of the elliptic flow in central Ne+Ne collisions relative to O+O has been observed, which is attributed to the elongated shape of $^{20}$Ne~\cite{ALICE:2025luc,ATLAS:2025nnt,CMS:2025tga}.

On the theory side, the picture of the dynamics of light ions collisions is not yet settled. On one side, hydrodynamical calculations with ab initio nuclear configurations predicted the enhancement of the elliptic flow in central Ne+Ne collisions~\cite{Giacalone:2024luz}, and this enhancement was found to be robust against the modeling of the pre-equilibrium stage~\cite{Karmakar:2026mdm} and to hold from kinetic theory to hydrodynamics~\cite{Ambrus:2026ptu}. For these reasons, the comparison between O+O and Ne+Ne collisions is particularly interesting because many model uncertainties cancel in their ratios. On the other hand, the lifetime of the fireball decreases with the system size, making the time needed to approach hydrodynamic behavior a larger fraction of the evolution. This allows the out-of-equilibrium dynamics to leave a stronger imprint on the final-state observables~\cite{Karmakar:2026mdm,Gale:2021emg}. This is why we expect the pre-equilibrium stage  to play a more prominent role in light-ion collisions than in large systems. A further effect, which is still not well understood, are the event-by-event fluctuations of the hydrodynamization time, which can likewise affect light-ion observables~\cite{Garcia-Montero:2026Salgado}.

Furthermore, the evolution of light-ion collisions has been studied widely using phenomenological Glauber-like hydrodynamical, transport and core--corona models~\cite{Loizides:2025ule,Huang:2025cjm,Constantin:2025ova,Ito:2026hec,Koley:2026gdn}.
Nevertheless, most of these studies focus on midrapidity. In light-ion systems, the already smaller local energy density decreases fast towards forward and backward rapidities. For this reason, the medium lives for a shorter time, and the initial geometry need not remain coherent along the longitudinal direction. Longitudinal observables in O+O and Ne+Ne collisions therefore allow one to study the onset of fluid-like behavior under varying conditions within a single collision system.

Along the beam direction, which has been extensively studied in large systems~\cite{CMS:2015xmx,ATLAS:2017rij,Wu:2018cpc,Garcia-Montero:2025bpn}, only the pseudorapidity distributions~\cite{Koley:2026gdn,Malik:2026wnx} and the longitudinal decorrelation of the initial eccentricity~\cite{Krupczak:2026byr} have been studied in O+O collisions at $\sqrt{s_{\rm NN}}=5.36$~TeV, while it has been proposed that nuclear shapes can be used to image the longitudinal structure of the QGP~\cite{Jia:2024lwr,Zhu:2026vql}.
A key observable which is still to be thoroughly studied and analyzed is flow decorrelation, $r_n(\eta)$, which measures the  twist of the event-plane angles and fluctuations of the flow magnitudes along rapidity~\cite{Bozek:2017qir,Pang:2015zrq}.  Flow decorrelations have been measured in Pb+Pb and p+Pb collisions at the LHC~\cite{CMS:2015xmx,ATLAS:2017rij} and in Au+Au collisions at RHIC~\cite{Nie:2019bgd}. In light-ion collisions, the smaller number of sources makes the initial state more susceptible to longitudinal fluctuations, while the deformation of $^{20}$Ne may produce differently oriented geometries at forward and backward rapidities. 
Both effects should be reflected in $r_n$ in light-ion collisions, making it a relevant observable to constrain the origin of the longitudinal fluctuations in heavy-ion collisions.

The rapidity-odd directed flow $v_1(\eta)$,  generated by a tilt of the initial fireball in the reaction plane~\cite{Bozek:2010bi,Jing:2022ehp}, offers a further complementary probe of the longitudinal structure. Interestingly, at RHIC, the charged-particle $v_1$ was found to be independent of system size between Au+Au and Cu+Cu collisions at fixed centrality~\cite{STAR:2008jgm}. Whether this system-size independence persists for much smaller nuclei is not yet established. Transport calculations at RHIC energies suggest that it breaks down below Cu+Cu, as the geometric driving of $v_1$ starts to compete with viscous damping~\cite{Nayak:2025flw,Nayak:2026sqz}. O+O and Ne+Ne collisions at the LHC will then allow the community to test the origin of $v_1$ in systems well below the size of Cu+Cu, and use them as probes of the longitudinal structure of the QGP.
	
However, the theoretical bottleneck lies in describing the physical mechanisms which lead to the breaking of boost invariance. Phenomenological models extend the transverse entropy deposition to finite rapidity through parametrized longitudinal profiles~\cite{Ke:2016jrd} or through local energy-momentum conservation of the participant nucleons and strings~\cite{Shen:2020jwv,Shen:2022oyg}. On the other hand, saturation-based approaches extend the glasma to (3+1)D, either through the small-$x$ evolution of the colliding nuclei~\cite{Schenke:2016ksl,McDonald:2020oyf,McDonald:2023qwc} or by resolving their finite longitudinal extent in classical Yang--Mills simulations~\cite{Schlichting:2020wrv,Ipp:2024ykh,Matsuda:2024mmr}. These approaches can differ substantially in the longitudinal deposition of energy and charge, especially at high energies~\cite{Constantin:2026hwh}. Here, we use the  \Dipper~\cite{Garcia-Montero:2023gex}, which computes the energy and charge deposition in the $k_\perp$-factorized limit of the CGC, so that its rapidity dependence follows from the momentum-fraction dependence of the unintegrated parton distributions. Light-ion collisions, where the nuclear structure is known from ab initio calculations \cite{Giacalone:2024luz}, offer a clean setting to test how such a three-dimensional initial geometry is encoded in the longitudinal structure of the final state.

In this work, we study the longitudinal structure of the collective dynamics in O+O and Ne+Ne collisions at $\sqrt{s_{\rm NN}}=5.36$~TeV with the multistage event-by-event framework MoViSH, which combines \textsc{\textbf{M}cDipper} initial conditions, \textbf{o}ut-of-equilibrium kinetic evolution, CL\textbf{Vi}sc viscous hydrodynamics, and \textbf{S}MAS\textbf{H} hadronic transport.
Besides confronting the model with the available midrapidity data on the multiplicity, the mean transverse momentum and the anisotropic flow, we extend the comparison between O$+$O and Ne$+$Ne collisions to the longitudinal direction. We find that the shape of $v_n(\eta)$ is nearly identical in the two systems, so that the Ne$+$Ne/O$+$O differences in $v_2$ and $v_3$ observed at midrapidity persist over the whole pseudorapidity range. We further present predictions for the rapidity-odd directed flow and the longitudinal flow decorrelation in the two systems.

This paper is organized as follows. We first introduce each stage of the framework in \cref{sec:setup}. We then present the numerical results in \cref{sec:results}, where the multiplicity, the radial flow and the anisotropic flow at midrapidity are compared to the experimental data, followed by the pseudorapidity dependence of the directed flow and the higher-order harmonics, as well as the longitudinal decorrelation. Finally, we summarize our findings and give an outlook in \cref{sec:summary}.\vspace{-4mm}

\section{Setup}\label{sec:setup}
MoViSH models each collision as a sequence of four stages: the 3D-resolved initial energy and charge deposition from {\Dipper}, a pre-equilibrium phase described by free streaming, (3+1)D viscous hydrodynamic evolution with CLVisc, and hadronic rescattering and decays with SMASH. We describe each stage in turn below.\vspace{-4mm}

\subsection{Initial stage: {\Dipper}}\label{sec:mcdipper}

The initial energy and charge densities for the hydrodynamic stage are generated with the 3D-resolved {\Dipper}~\cite{Garcia-Montero:2023gex,garcia_montero_2026_20179552}. The model is built on the Color Glass Condensate (CGC) effective theory~\cite{Garcia-Montero:2025hys} and works in its $k_\perp$-factorized limit, where the local energy and conserved-charge densities are obtained as moments of the single-inclusive gluon and quark spectra, both evaluated at leading order (LO)\footnote{In this picture, gluons are produced through radiative processes, whereas at high energies, quark production enters already at leading order via the stopping of collinear projectile quarks, which are deflected from their light-cone trajectories by multiple-scatterings with the target's gluons~\cite{Garcia-Montero:2024jev}. }. 

The energy density $(e\tau)_0$ can be computed by getting the first moment of the gluon and (sea)quark distributions,
\begin{equation}
	(\tau e)_0 =\int d^2\pT~|\pT|~\left[K_g \frac{dN_{g}}{d^2\xT d^2\pT dy} + \sum_{f,\bar{f}} \frac{dN_{q_f}}{d^2\xT d^2\pT dy}\right]_{y=\eta_s}\;.
	\label{eq:EnergyWithKFactor}
\end{equation}
For brevity of presentation, we will refer the reader to \cite{Garcia-Montero:2023gex} for the base details of the modeling, including the production formulas. 
Following also  Ref.~\cite{Garcia-Montero:2023gex}, the gluon contribution is multiplied by a phenomenological factor $K_g$, which absorbs both the uncertainty in the overall normalization and higher-order corrections to gluon production.

Similarly, the net-charge densities $(n_f\tau)_0$ of the light flavors $f=[u,d,s]$, are taken using the zeroth-order moments of the net-quark distribution,
\begin{equation}
	(\tau n_f)_0 =\int d^2\pT~\left[\frac{dN_{q_f}}{d^2\xT d^2\pT dy} - \frac{dN_{\bar{q}_f}}{d^2\xT d^2\pT dy}\right]_{y=\eta_s} \,,
	\label{eq:QuarkCharges}
\end{equation}
where the single-inclusive quark spectra are given by the deflection of collinear quarks from the projectile by the gluons in the target ~\cite{Dumitru:2002qt,Dumitru:2005gt}. It is important to state that within approximation of the CGC formalism, kinematics relate the targets' $x$ to rapidity in a straightforward manner, making it possible to identify the light-cone momentum fraction in the projectile and target, namely $x_{1/2}=\frac{\pT}{\sqrt{s_{NN}}} e^{\pm y}$.

The production formulas in \cref{eq:EnergyWithKFactor,eq:QuarkCharges} depend on the color-field configurations assumed for the incoming targets. To model these correlations, we use the impact-parameter dependent saturation (IP-Sat) model~\cite{Kowalski:2006hc,Kowalski:2003hm}. In what follows, we will use the same parameters and evolution of the initial state as in Ref.~\cite{Garcia-Montero:2025bpn}, where the reader can find all the information of our model. However, for the transverse spatial modeling in this work, we only employ \Dipper\ at the nucleon level without thickness fluctuations, since it gives a better description of the final-state observables. Furthermore, the $K_g$ in {\Dipper} is set to 2.18 by calibrating the charged-particle multiplicity at midrapidity ($|\eta|<0.5$, $p_T>0.27$ GeV) in 5--10\% O+O collisions to ATLAS measurements.

For the nucleon configurations, we take the clustered configurations from the ab initio PGCM~\cite{Giacalone:2024luz}, because previous studies~\cite{Giacalone:2024luz} found nearly identical Ne+Ne/O+O ratios of the elliptic flow for different ab initio configurations, and, compared to NLEFT, PGCM configurations do not require handling the weights of the initial configurations, which reduces the required statistics. A systematic comparison between different ab initio configurations is left for future work.

\subsection{Out-of-equilibrium kinetic evolution: Free streaming}\label{FS}
The initial energy density provided by \Dipper\ is far from local equilibrium, so there should be a pre-equilibrium stage before the hydrodynamic evolution.
Such a stage can be described by KoMPoST~\cite{Kurkela:2018vqr,Kurkela:2018wud} and its (3+1)D extension~\cite{Du:2025hyk}, where the out-of-equilibrium evolution is computed with kinetic response functions for small perturbations on top of a locally homogeneous background.
However, this linearized treatment is questionable in light-ion collisions, where the energy density varies strongly over the causal region set by the duration of the pre-equilibrium stage.
In order to capture part of the physics in the pre-equilibrium stage, we evolve it with free streaming~\cite{Liu:2015nwa,Nijs:2020roc} from $\tau_0=0.01$~fm/$c$ to $\tau_{\rm hydro}=0.6$~fm/$c$.
The energy-momentum tensor at the hydro starting time $\tau_{\rm hydro}$ is given by
\begin{equation}
\begin{split}
T^{\mu\nu}(&\tau_{\rm hydro},\mathbf{x}_\perp,\eta_s)=\frac{1}{\tau_{\rm hydro}}\\
&\times\int_0^{2\pi}\frac{d\phi}{2\pi}\,\hat{v}^\mu\hat{v}^\nu\,(\tau e)_0\left(\mathbf{x}_\perp-\tau_{\rm hydro} \hat{\mathbf v}_\perp,\eta_s\right),
\end{split}
\end{equation}
where $(\tau e)_0$ is the initial energy density from \Dipper, and $\hat{v}^\mu=(1, \hat{\mathbf v}_\perp,0)$, $\hat{\mathbf{v}}_\perp=v_{\rm fs} (\cos\phi,  \sin\phi)$.
Following Ref.~\cite{Nijs:2020roc}, we introduce an effective free-streaming velocity $v_{\rm fs}$, which interpolates between free streaming ($v_{\rm fs}=1$) and no transverse expansion ($v_{\rm fs}=0$) in the pre-equilibrium stage. In this work, we take $v_{\rm fs}=0.6$.
Since the partons in Eq.~(\ref{eq:EnergyWithKFactor}) are evaluated at $y=\eta_s$, which holds at leading order in the high-energy limit~\cite{Greif:2017bnr}, they carry zero longitudinal momentum in the local frame of each $\eta_s$ slice and stream only in the transverse plane at fixed $\eta_s$, so different $\eta_s$ slices evolve independently in this stage.
At $\tau_{\rm hydro}$, the energy density $e$ and the fluid velocity $u^\mu$ are obtained from the Landau matching condition $T^{\mu}_{\ \nu}u^\nu=e\,u^\mu$. 
The remaining components of $T^{\mu\nu}$ initialize the bulk pressure $\Pi=P_{\rm iso}-P(e)$ and the shear stress tensor $\pi^{\mu\nu}=T^{\mu\nu}-e\,u^\mu u^\nu+P_{\rm iso}\Delta^{\mu\nu}$, where $P_{\rm iso}=-\frac{1}{3}\Delta_{\mu\nu}T^{\mu\nu}$ is the isotropic pressure and $P(e)$ is the equilibrium pressure given by the equation of state.

\subsection{Hydrodynamics: CLVisc}\label{CLVisc}
The subsequent space-time evolution of the QGP medium is simulated using the CLVisc framework~\cite{Wu:2021fjf, Pang:2018zzo}, which numerically solves the energy-momentum conservation equations,
\begin{equation}
\partial_\mu T^{\mu\nu}=0,\qquad
T^{\mu\nu}=e\,u^\mu u^\nu-(P+\Pi)\Delta^{\mu\nu}+\pi^{\mu\nu}.
\end{equation}
Since the QGP medium is not fully in local thermal equilibrium, the dissipative currents are evolved according to the Israel-Stewart-like equations~\cite{Denicol:2018wdp},
\begin{equation}
\begin{split}
\tau_{\Pi}&D\Pi+\Pi=-\zeta\theta-\delta_{\Pi\Pi}\Pi\theta+\lambda_{\Pi\pi}\pi^{\mu\nu}\sigma_{\mu\nu},\\
\tau_\pi\Delta^{\mu\nu}_{\alpha\beta}&D\pi^{\alpha\beta}+\pi^{\mu\nu}=2\eta\sigma^{\mu\nu}\\
&-\delta_{\pi\pi}\pi^{\mu\nu}\theta-\tau_{\pi\pi}\pi^{\lambda\langle\mu}\sigma^{\nu\rangle}_{\lambda}+\varphi_7\pi^{\langle\mu}_{\alpha}\pi^{\nu\rangle\alpha}.
\end{split}
\end{equation}
Here $D=u^\mu\partial_\mu$ is the comoving time derivative, $\Delta^{\mu\nu}=g^{\mu\nu}-u^\mu u^\nu$ is the spatial projector, $\nabla^\mu=\Delta^{\mu\nu}\partial_\nu$, $\theta=\partial_\mu u^\mu$ is the expansion rate, and $\sigma^{\mu\nu}=\nabla^{\langle\mu}u^{\nu\rangle}$ is the shear tensor. The notation $A^{\langle\mu\nu\rangle}\equiv\Delta^{\mu\nu}_{\alpha\beta}A^{\alpha\beta}$ denotes the symmetric and traceless projection transverse to $u^\mu$, with $\Delta^{\mu\nu}_{\alpha\beta}=\frac{1}{2}(\Delta^\mu_\alpha\Delta^\nu_\beta+\Delta^\nu_\alpha\Delta^\mu_\beta)-\frac{1}{3}\Delta^{\mu\nu}\Delta_{\alpha\beta}$. $\eta$ and $\zeta$ are the shear and bulk viscosities, and $\tau_\pi$ and $\tau_\Pi$ are the corresponding relaxation times. 
The relaxation times and the second-order transport coefficients are taken from Refs.~\cite{Denicol:2012cn,Denicol:2014vaa}.

We adopt the temperature-dependent specific shear and bulk viscosities from the JETSCAPE Bayesian analysis~\cite{JETSCAPE:2020mzn}. Since the extracted viscosities depend on the viscous corrections $\delta f$ at particlization, we take those obtained with the Grad 14-moment $\delta f$, which is consistent with our particlization (see below),
{\small
\begin{equation}
\begin{gathered}
\frac{\eta}{s}(T)=
\begin{cases}
(\eta/s)_{\rm kink}+a_{\rm low}(T-T_\eta), & T<T_\eta,\\
(\eta/s)_{\rm kink}+a_{\rm high}(T-T_\eta), & T\geq T_\eta,
\end{cases}\\
\frac{\zeta}{s}(T)=\frac{(\zeta/s)_{\max}\Lambda^2}{\Lambda^2+(T-T_\zeta)^2},\quad
\Lambda=w_\zeta\left[1+\lambda_\zeta\,{\rm sign}(T-T_\zeta)\right].
\end{gathered}
\end{equation}}
Starting from their maximum a posteriori values, we adjust the parameters within the $90\%$ credible interval of the posterior distribution, so that the mean transverse momentum and the anisotropic flow in central collisions are close to the experimental data. The resulting parameters are $T_\eta=0.223$~GeV, $(\eta/s)_{\rm kink}=0.15$, $a_{\rm low}=-0.2$~GeV$^{-1}$, $a_{\rm high}=1.66$~GeV$^{-1}$, $(\zeta/s)_{\max}=0.16$, $T_\zeta=0.12$~GeV, $w_\zeta=0.072$~GeV and $\lambda_\zeta=-0.465$.
The equation of state is taken from the HotQCD Collaboration~\cite{HotQCD:2014kol}.

When the local temperature of the QGP drops below the freeze-out temperature $T_{\rm frz}=154$~MeV, we use the Cornelius algorithm~\cite{Huovinen:2012is} to construct the freeze-out hypersurface and extract the local thermal information on it. Fluid cells that are already below $T_{\rm frz}$ at $\tau_{\rm hydro}$ are particlized on the initial constant-$\tau$ surface. The momenta of the thermal hadrons are sampled from the Cooper-Frye formula~\cite{Cooper:1974mv},
\begin{equation}
E\frac{d^3N_i}{d^3p}=\frac{g_i}{(2\pi)^3}\int_\Sigma p^\mu d\Sigma_\mu\, f_{{\rm eq},i}\left(1+\delta f_i\right),
\label{eq:CooperFrye}
\end{equation}
where $g_i$ is the degeneracy of hadron species $i$, $d\Sigma_\mu$ is the normal vector of the hypersurface element, and $f_{{\rm eq},i}$ is the Fermi-Dirac or Bose-Einstein distribution. Consistent with the JETSCAPE viscosities used in the hydrodynamic stage, the viscous corrections $\delta f_i=\delta f_i^{\rm shear}+\delta f_i^{\rm bulk}$ follow the Grad 14-moment method~\cite{JETSCAPE:2020mzn,McNelis:2019auj},
\begin{equation}
\begin{aligned}
\delta f_i^{\rm shear}&=\left(1\pm f_{{\rm eq},i}\right)\frac{p^\mu p^\nu\pi_{\mu\nu}}{2T^2(e+P)},\\
\delta f_i^{\rm bulk}&=\left(1\pm f_{{\rm eq},i}\right)\left[(c_0-c_2)m_i^2+(4c_2-c_0)(u\cdot p)^2\right]\Pi,
\end{aligned}
\end{equation}
where the coefficients $c_0(T)$ and $c_2(T)$ are determined by the Landau matching condition $\delta e=0$ and the bulk pressure matching condition $\delta P=\Pi$ for the hadron resonance gas, and are taken from the tables of iS3D~\cite{McNelis:2019auj}. To ensure a positive distribution function, $\delta f_i$ is restricted to $|\delta f_i|\leq1$.
In this work, we oversample 1000 times for each hydrodynamic event. The sampled hadrons then undergo hadronic rescatterings and resonance decays in the transport model SMASH~\cite{SMASH:2016zqf}.

\subsection{Hadronic transport: SMASH}

Following particlization of the hydrodynamic fields via the Cooper-Frye prescription (\cref{eq:CooperFrye}), the resulting hadrons are evolved using the hadronic transport code SMASH as an afterburner~\cite{SMASH:2016zqf}. SMASH is a relativistic Boltzmann approach that describes the non-equilibrium hadronic rescattering phase, accounting for elastic and inelastic collisions, resonance formation and decay, and the explicit propagation of all hadron species (see \cite{Elfner:2025ojd} and references therein). Including SMASH into the hybrid evolution captures dynamics not included by only using a decay feed-down \cite{Mazeliauskas:2018irt}, such as particle  regeneration \cite{Garcia-Montero:2021haa}, particle spectra modification due to re-scattering, and particle correlations, which are all relevant for the observables which will be presented in the next sections~\cite{Teaney:2000cw,Song:2010aq,Ryu:2017qzn}.

\begin{figure}[t]
	\centering
	\includegraphics[width=\linewidth]{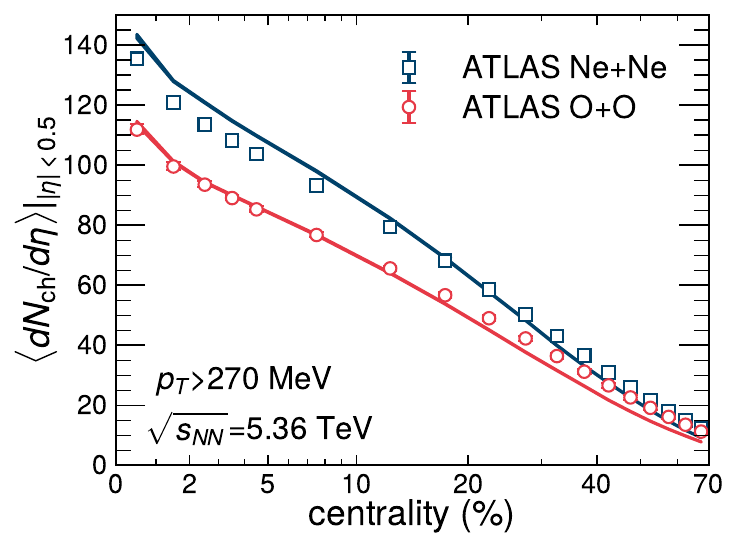}
	\caption{Centrality dependence of charged-particle production at midrapidity in O$+$O and Ne$+$Ne collisions at $\sqrt{s_{NN}}=5.36$ TeV. The theoretical results (curves) are compared with the ATLAS data~\cite{ATLAS:2026zgq}. The statistical uncertainties of the calculations are smaller than the line width.}
	\label{fig:dndeta_cent}
\end{figure}

\begin{figure*}[t]
	\centering
	\includegraphics[width=.88\linewidth]{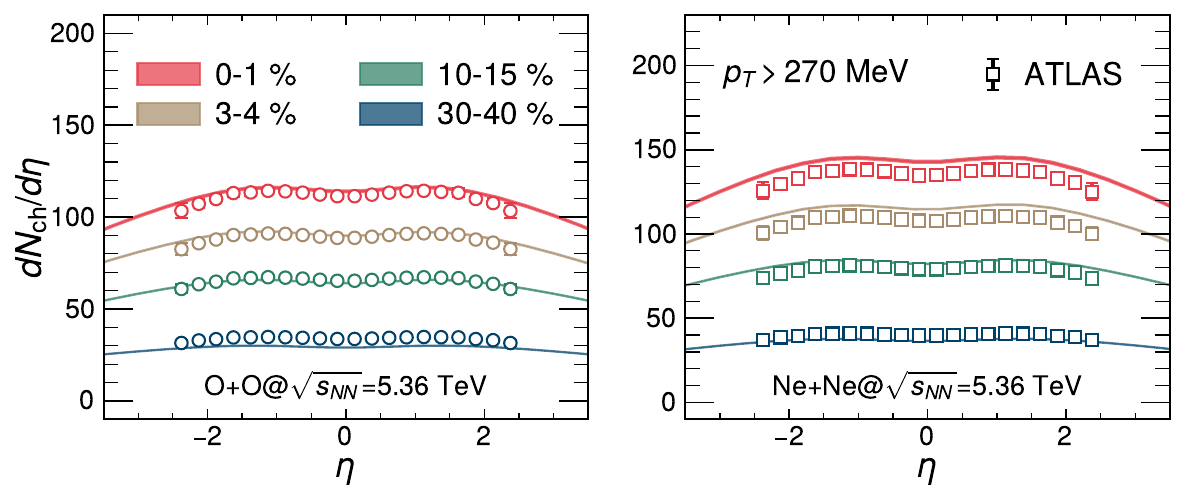}
	\caption{Pseudorapidity distribution of charged particle density, $dN_{\rm ch}/d\eta$, in O$+$O and Ne$+$Ne collisions at $\sqrt{s_{NN}}=5.36$ TeV. Theoretical results are compared to ATLAS measurements.}
	\label{fig:dNdEta_ATLAS}
\end{figure*}
\section{Results}\label{sec:results}
We generate about 20,000 minimum-bias {\Dipper} initial conditions for O$+$O and Ne$+$Ne collisions at $\sqrt{s_{NN}}=5.36$ TeV.
Each event is evolved with free streaming up to $\tau_{\rm hydro}=0.6$ fm/$c$ and then with viscous hydrodynamics until the local temperature drops to $T_{\rm frz}=$ 154 MeV, where the fluid is converted into hadrons via the Cooper–Frye prescription; the subsequent hadronic rescatterings and decays are described by SMASH.
The final events are reclassified into centrality bins by sorting the total transverse energy $E_T$ of charged particles in $3<|\eta|<5$, similar to the centrality definition used by CMS~\cite{CMS:2026sai}.

\subsection{Multiplicity of charged hadrons}

\cref{fig:dndeta_cent} shows the centrality dependence of the midrapidity ($|\eta|<0.5$) charged-particle multiplicity, $\langle dN_{\rm ch}/d\eta\rangle$, in O$+$O and Ne$+$Ne collisions at $\sqrt{s_{NN}}=5.36$ TeV. The theoretical results are compared with the ATLAS measurement over the full $0$--$70\%$ centrality range.
We can observe that in central O+O collisions, the model gives a good description of the multiplicity by virtue of the calibration in this region, but it visibly undershoots the ATLAS data toward peripheral collisions.
This difference may arise from uncertainties in the theoretical description, in particular the scaling of the initial entropy deposition with the participant density~\cite{Moreland:2014oya}, or from differences in the centrality determination between theory and experiment, to which peripheral bins are most sensitive~\cite{ATLAS:2026zgq}.
And naturally, due to a higher number of participants, the Ne$+$Ne multiplicities lie systematically above O$+$O at every centrality, as expected for the larger system.
Since $K_g$ calibrated in O+O is applied to Ne+Ne, the multiplicity in central Ne+Ne collisions is overestimated by about 5\%. Additionally, as it was shown in Ref.~\cite{Giacalone:2024luz}, using alternative structure computations such as ones computed using Nuclear Lattice Effective Field Theory (NLEFT) can lead to a lower Ne+Ne/O+O multiplicity ratio, alleviating the observed excess in Ne+Ne multiplicity.

We further compared our simulation results on the pseudorapidity dependence of $dN_{\rm ch}/d\eta$ to the ATLAS measurements with $p_T>0.27$ GeV in \cref{fig:dNdEta_ATLAS}.
The shape of the longitudinal structure of the charged-particle density is well reproduced in both O$+$O and Ne$+$Ne collisions. 
The magnitude is well described in central O$+$O collisions, while it is overestimated by about 5\% in central Ne$+$Ne collisions, as we already see in Fig.~\ref{fig:dndeta_cent}.
In Appendix, we also show the particle density extrapolated to $p_T=0$. There we see a difference in the pseudorapidity dependence between theory and experiment: the model increasingly underestimates the data toward larger $|\eta|$.
Since this difference disappears once the fiducial cut $p_T>0.27$ GeV is applied, it originates predominantly from the very low-$p_T$ region, which is less friendly to a hydrodynamic description.

\begin{figure*}[htb]
    \centering
    \includegraphics[width=.328\linewidth]{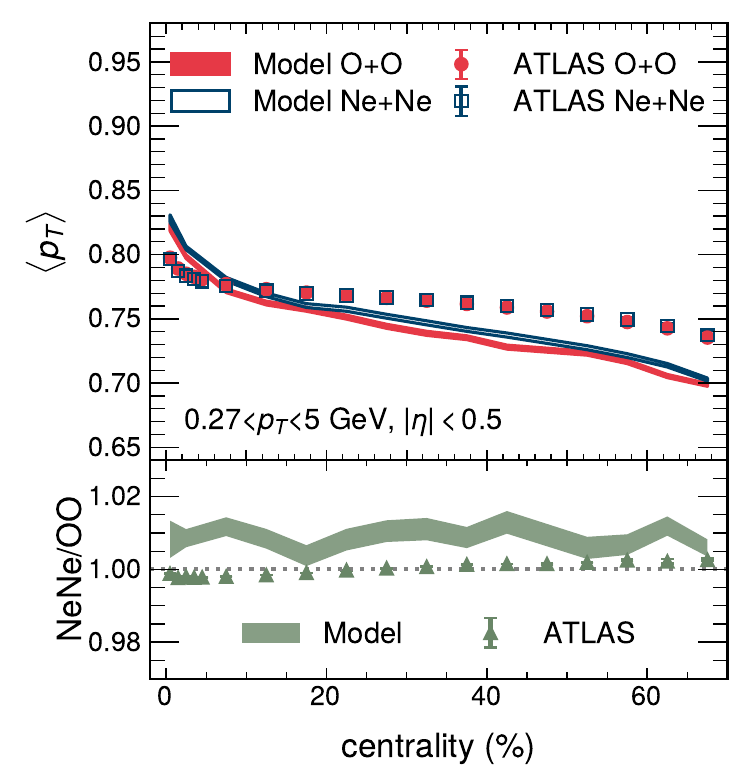}
    \includegraphics[width=.328\linewidth]{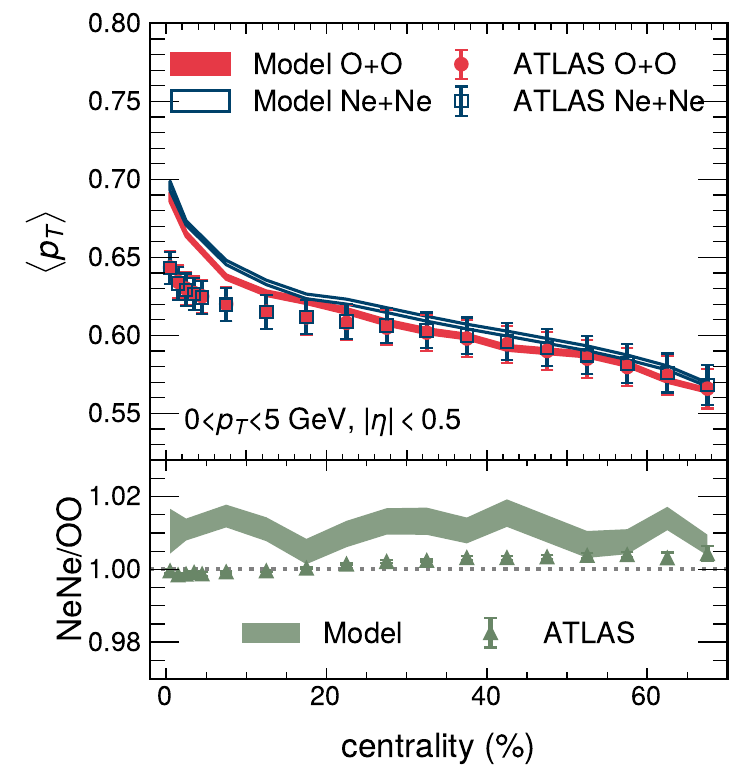}
    \includegraphics[width=.328\linewidth]{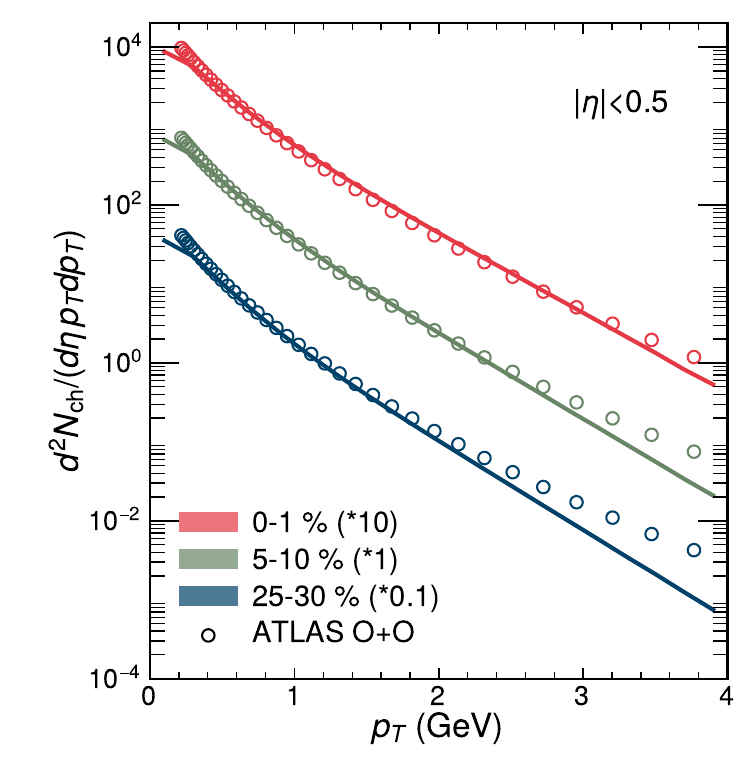}
    \caption{Centrality dependence of the charged-particle mean $p_T$ ($\langle p_T\rangle$) with $0.27<p_T<5$ GeV (left) and $0<p_T<5$ GeV (middle) in O$+$O and Ne$+$Ne collisions, and their respective ratios. The charged-particle transverse momentum spectra in O$+$O collisions for three typical centrality bins are shown in the right panel. Data are from ATLAS~\cite{ATLAS:2026zgq}.}
    \label{fig:radial-flow}
\end{figure*}

\begin{figure}[h]
	\centering
	\includegraphics[width=\linewidth]{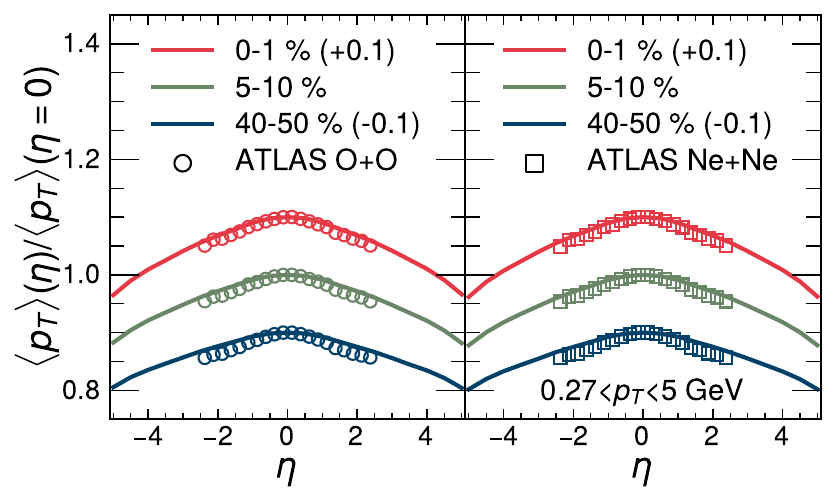}
	\caption{Pseudorapidity dependence of $\langle p_T \rangle$ in O$+$O and Ne$+$Ne central collisions.}
	\label{fig:meanpT_eta}
\end{figure}
\subsection{Radial flow}
Besides the particle yields, the transverse momentum of the produced particles carries information on the collective expansion of the system. The pressure gradients in the QGP drive a radial flow, which pushes particles toward higher $p_T$ and is reflected in the mean $p_T$ and the shape of the $p_T$ spectrum.

\cref{fig:radial-flow} compares our results with the ATLAS measurements~\cite{ATLAS:2026zgq} of the centrality dependence of the charged-particle mean $p_T$, $\langle p_T\rangle$, with $0.27<p_T<5$ GeV (left) and $0<p_T<5$ GeV (middle), together with the Ne$+$Ne/O$+$O ratios in the lower panels, as well as the $p_T$ spectra in O$+$O collisions for three typical centrality bins (right). 
Overall, the model reproduces the magnitude of $\langle p_T\rangle$ and gives a nice description of the $p_T$ spectra in the intermediate $p_T$ region, $0.4\lesssim p_T\lesssim2$ GeV.
But the mean $p_T$ decreases faster toward peripheral collisions than the experimental data. This may share the same origin as the centrality dependence of the multiplicity.
Moreover, the model overestimates the Ne$+$Ne/O$+$O ratio systematically by about 1\%, which may be attributed to the overestimated multiplicity in Ne$+$Ne collisions.

In order to compare the longitudinal structure of the mean $p_T$ to experimental results, we normalize $\langle p_T \rangle(\eta)$ by its midrapidity value. \cref{fig:meanpT_eta} shows the pseudorapidity dependence of $\langle p_T \rangle(\eta)/\langle p_T\rangle(\eta=0)$ in O$+$O and Ne$+$Ne collisions for three typical centrality bins, shifted by $\pm0.1$ for visibility.
In both systems $\langle p_T\rangle$ peaks at midrapidity and falls off smoothly toward $|\eta|\approx5$, by about $9$--$13\%$ relative to its midrapidity value, with a steeper fall-off in central collisions.
The comparison to ATLAS data within $|\eta|<2.4$ also demonstrates that the model gives a reasonable longitudinal structure, even though the magnitude still needs further exploration.

\subsection{Directed flow $v_1$}
As shown in our earlier work \cite{Garcia-Montero:2025bpn}, the hybrid framework with rapidity-resolved {\Dipper} initial conditions is in excellent agreement with measurements of the directed flow coefficient, $v_1$.
Since $v_1$ depends on the response to the \textit{tilt} of the fireball along the rapidity direction~\cite{Bozek:2010bi,Bozek:2011ua}, this observable is quite sensitive to the initial longitudinal structure. 

In this work, the directed flow is evaluated with respect to the spectator plane following
Ref.~\cite{ALICE:2013xri}, using the conventions of
Ref.~\cite{Garcia-Montero:2025bpn}. 
The directed flow with respect to the projectile and target spectator planes is calculated separately as
\begin{equation}\label{eq:v_1}
v_1\{\Psi_{\mathrm{SP}}^{\mathrm{p/t}}\}
=
\pm\frac{1}{\sqrt{2}}
\left[
\frac{\left\langle u_x Q_x^{\mathrm{p/t}}\right\rangle}
{\sqrt{\left|\left\langle Q_x^{\mathrm t}Q_x^{\mathrm p}\right\rangle\right|}}
+
\frac{\left\langle u_y Q_y^{\mathrm{p/t}}\right\rangle}
{\sqrt{\left|\left\langle Q_y^{\mathrm t}Q_y^{\mathrm p}\right\rangle\right|}}
\right],
\end{equation}
where the upper (lower) sign corresponds to the projectile-side
(target-side) spectator plane. Here, $u_x=\cos\phi$ and $u_y=\sin\phi$
are evaluated for charged particles in a given rapidity bin, and
$\langle\cdots\rangle$ denotes an average over particles and events.
The vectors $\mathbf{Q}^{\mathrm p}$ and $\mathbf{Q}^{\mathrm t}$ characterize the transverse deflection of the projectile- and target-side spectators, respectively, and are constructed from the transverse positions of spectator nucleons in \Dipper\ following Ref.~\cite{Garcia-Montero:2025bpn}.
The rapidity-odd component is then obtained by averaging the two
spectator-plane results,
\begin{equation}
v_1^{\rm odd}\{\Psi_{\rm SP}\}
=
\frac{1}{2}
\left[
v_1\{\Psi_{\mathrm{SP}}^{\mathrm p}\}
+
v_1\{\Psi_{\mathrm{SP}}^{\mathrm t}\}
\right].
\end{equation}

\begin{figure}[htbp]
    \centering
    \includegraphics[width=\linewidth]{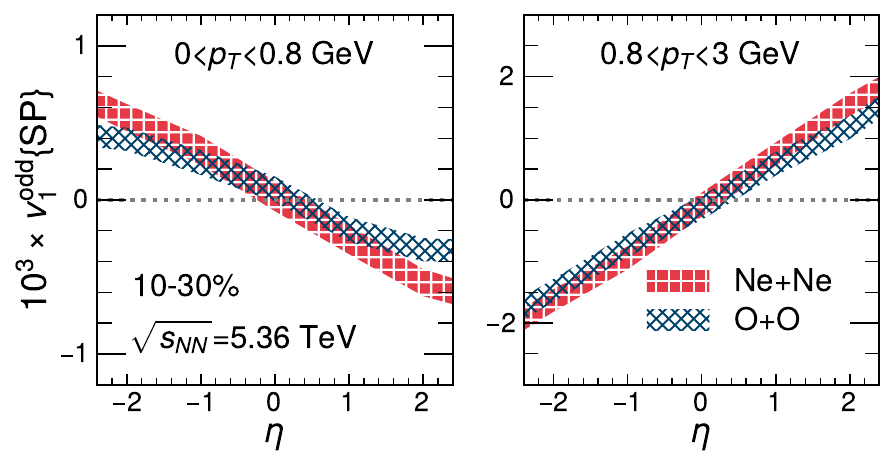}
    \caption{Rapidity-odd directed flow, $v_1^{\rm odd}(\eta)$, of charged particles calculated with the spectator-plane method for 10--30\% O$+$O and Ne$+$Ne at $\sqrt{s_{NN}}=5.36$ TeV. }
    \label{fig:v1odd}
\end{figure}
\cref{fig:v1odd} shows the rapidity-odd directed flow $v_1^{\rm odd}(\eta)$ of charged particles in O$+$O and Ne$+$Ne collisions in the 10--30\% centrality class, with $0<p_T<0.8$ GeV (left) and $0.8<p_T<3$ GeV (right).
Due to the small magnitude of the signal, we increase the statistics in this centrality class to 14,000 events for both systems. Since these additional events are selected at the level of the initial conditions, the centrality here is defined by the initial-state estimator $\int d^2x_\perp\,[\tau e]_0^{2/3}$ at midrapidity~\cite{Garcia-Montero:2023gex} instead of the final-state $E_T$. This is justified since directed flow usually does not have a strong centrality dependence~\cite{STAR:2008jgm}.
On the other hand, we show the results in two different $p_T$ ranges because $v_1^{\rm odd}$ changes sign as a function of $p_T$~\cite{ALICE:2013xri}, so that the contributions below and above the zero crossing partially cancel each other in the $p_T$-integrated $v_1^{\rm odd}$. In this way, the signal is more significant, which may also be useful for experimental measurements.
And we only present results in mid-central interval, 10--30\%, where a sufficient number of spectators remains to define the spectator plane while the final-state particle multiplicity is still large enough to ensure good statistical precision.
As expected, \cref{fig:v1odd} shows that $v_1^{\rm odd}$ crosses zero approximately linearly at midrapidity in both collision systems, with opposite slopes in the two $p_T$ ranges. This shows that the rapidity-odd component of directed flow also develops in O$+$O and Ne$+$Ne collisions. 

Moreover, Ne$+$Ne collisions show a larger magnitude of $v_1^{\rm odd}$ than O$+$O collisions at forward rapidities, especially at low $p_T$. The rapidity-odd directed flow originates from the tilted initial geometry of the fireball and is reduced by viscous damping during the expansion. A recent transport-model study found that this damping becomes weaker as the system size increases~\cite{Nayak:2026sqz}, which may explain the larger $v_1^{\rm odd}$ in Ne$+$Ne collisions. 
This is noteworthy, since at RHIC energies directed flow was found to be independent of the size of the colliding system at fixed centrality, within uncertainties, for Cu$+$Cu and Au$+$Au collisions, despite a mass ratio of about three~\cite{STAR:2008jgm}.  The STAR results are, however, integrated over $p_T$, whereas here $v_1^{\rm odd}$ is shown in two $p_T$ ranges in which its slopes have opposite signs. In a transport-model study at $\sqrt{s_{NN}}=200$ GeV, the system-size dependence of $dv_1/d\eta$ was found to differ between low and high $p_T$~\cite{Nayak:2025flw}, so that $p_T$-integrated measurements may obscure system-size effects.

\subsection{Higher order flow $v_n$}
\begin{figure}[t]
    \centering
    \includegraphics[width=\linewidth]{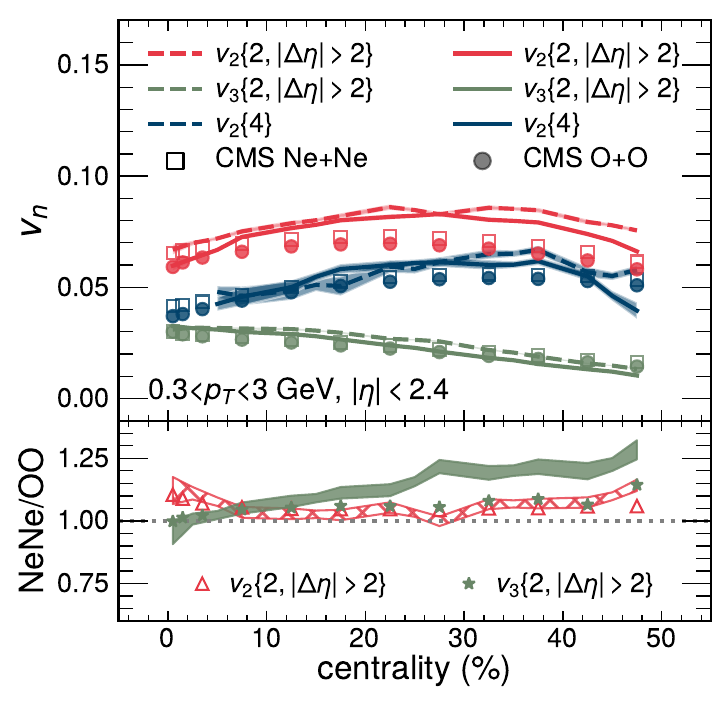}
    \caption{Centrality dependence of anisotropic flow, $v_2\{2,|\Delta\eta|>2\}$, $v_3\{2,|\Delta\eta|>2\}$ and $v_2\{4\}$, in O$+$O and Ne$+$Ne collisions at $\sqrt{s_{NN}}=$ 5.36 TeV and their respective ratios.}
    \label{fig:vn}
\end{figure}

\begin{figure}[h]
    \centering
    \includegraphics[width=\linewidth]{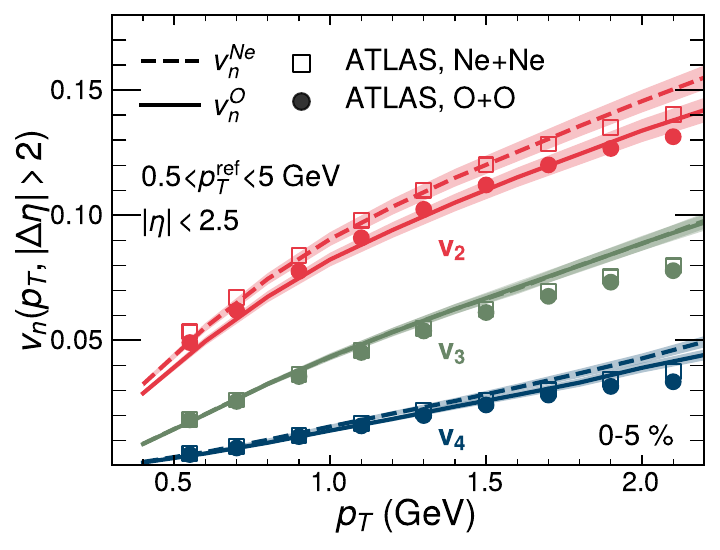}
    \caption{$p_T$ dependence of anisotropic flow, $v_2\{2,|\Delta\eta|>2\}$, $v_3\{2,|\Delta\eta|>2\}$ and $v_4\{2,|\Delta\eta|>2\}$, in central O$+$O and Ne$+$Ne collisions at $\sqrt{s_{NN}}=$ 5.36 TeV.}
    \label{fig:vn-pT}
\end{figure}

\begin{figure*}[t]
	\centering
	\includegraphics[width=\linewidth]{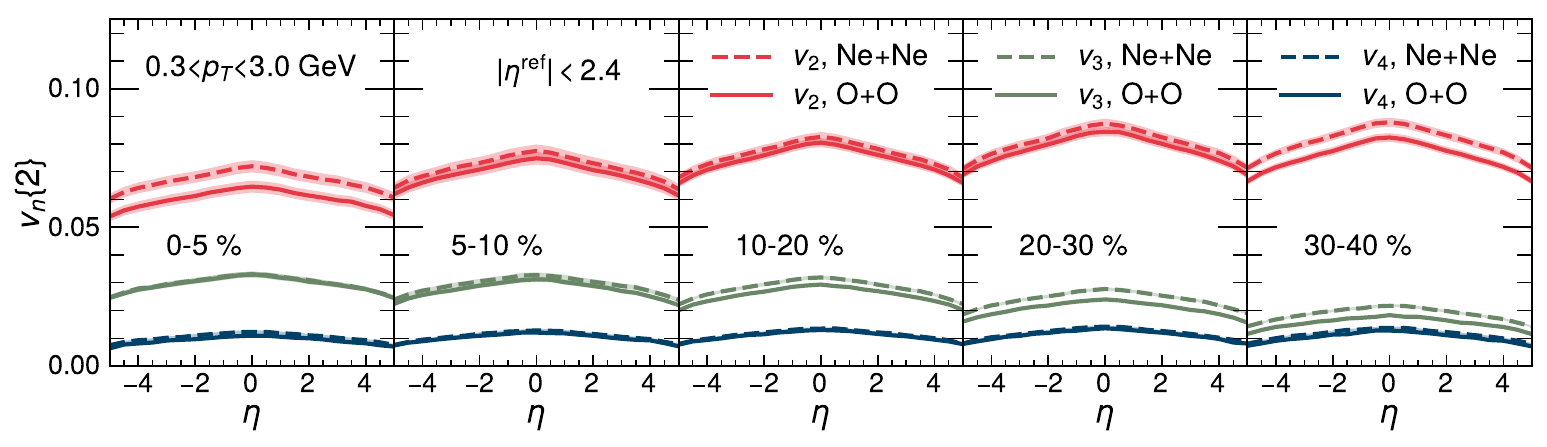}
	\caption{Pseudorapidity dependence of the momentum anisotropies $v_2(\eta)$, $v_3(\eta)$ and $v_4(\eta)$ in five centrality classes for O$+$O and Ne$+$Ne collisions at $\sqrt{s_{NN}}=$ 5.36 TeV.}
	\label{fig:vn-eta}
\end{figure*}

Beyond directed flow, the azimuthal distribution of produced particles is characterized by the higher Fourier harmonics $v_n$, $dN/d\phi \propto 1+2\sum_n v_n \cos[n(\phi-\Psi_n)]$, with the elliptic ($v_2$), triangular ($v_3$) and quadrangular ($v_4$) coefficients encoding the hydrodynamic response to anisotropies of the initial geometry, generated by both the average overlap geometry and event-by-event fluctuations~\cite{Alver:2010gr,Heinz:2013th}.
We examine in turn their centrality dependence (\cref{fig:vn}), their $p_T$-differential behavior (\cref{fig:vn-pT}), and their pseudorapidity dependence (\cref{fig:vn-eta}).

In this work, the flow coefficients are calculated with the multi-particle cumulant method~\cite{Borghini:2001vi,Bilandzic:2010jr,Borghini:2000sa}. The integrated two- and four-particle cumulants are defined as $c_n\{2\}=\langle\!\langle 2\rangle\!\rangle$ and $c_n\{4\}=\langle\!\langle 4\rangle\!\rangle-2\langle\!\langle 2\rangle\!\rangle^2$, with the correlators
\begin{equation}
\langle 2\rangle \equiv\left\langle e^{in(\phi_1-\phi_2)}\right\rangle,\quad
\langle 4\rangle \equiv\left\langle e^{in(\phi_1+\phi_2-\phi_3-\phi_4)}\right\rangle,
\end{equation}
which give $v_n\{2\}=\sqrt{c_n\{2\}}$ and $v_n\{4\}=(-c_n\{4\})^{1/4}$. The differential flow is obtained from
\begin{equation}
v_n^\prime\{2\}=\frac{d_n\{2\}}{\sqrt{c_n\{2\}}}=\frac{\langle\!\langle 2^\prime\rangle\!\rangle}{\sqrt{\langle\!\langle 2\rangle\!\rangle}},\quad
\langle 2^\prime\rangle\equiv\left\langle e^{in(\psi_1-\phi_2)}\right\rangle,
\end{equation}
where $\psi$ is the azimuthal angle of the particle of interest in a narrow $p_T$ or $\eta$ bin, and $\phi$ that of the reference particles in a broad kinematic range. To suppress non-flow correlations, in $v_n\{2,|\Delta\eta|>2\}$ the two particles are taken from two subevents separated by a pseudorapidity gap $|\Delta\eta|>2$; for the differential flow, the particles of interest are taken from one subevent and the reference particles from the other, and the results from the two sides are averaged. As in \cref{eq:v_1}, $\langle\ldots\rangle$ denotes the average over particles in an event, while $\langle\!\langle\ldots\rangle\!\rangle$ denotes the average over all particles and then over all events.

The reader can find the centrality dependence of $v_2\{2, |\Delta\eta|>2\}$, $v_3\{2,|\Delta\eta|>2\}$, and $v_2\{4\}$ at midrapidity in O$+$O and Ne$+$Ne collisions in \cref{fig:vn}, together with the corresponding Ne/O ratios.
Both $v_2\{2, |\Delta\eta|>2\}$ and $v_2\{4\}$ rise from central collisions to a broad maximum around $20$--$40\%$ centrality before decreasing toward peripheral collisions, while $v_3\{2, |\Delta\eta|>2\}$ falls monotonically as the collisions become more peripheral.
This centrality dependence is similar to that of the CMS data~\cite{CMS:2025tga}. However, $v_2$ is overestimated by up to about $10\%$ in non-central collisions, which we attribute to the theoretical uncertainties of the model, since its parameters have not been systematically tuned to the flow data.
For the Ne/O ratios, consistent with experimental data and other hybrid models~\cite{ALICE:2025luc,Giacalone:2024luz}, $v_2\{2,|\Delta\eta|>2\}$ is larger in Ne$+$Ne than in O$+$O collisions, and our model reproduces the measured $v_2$ ratio nicely, including its enhancement to about $1.1$ in the most central collisions. For $v_3\{2,|\Delta\eta|>2\}$, the two systems are similar in central collisions, in agreement with the data, while the Ne/O ratio increases toward peripheral collisions, where it is overestimated by about $0.1$ above $25\%$ centrality.
We have checked that the initial triangularity at midrapidity is similar in the two systems, with a Ne$+$Ne/O$+$O ratio of $\varepsilon_3\{2\}$ between 0.91 and 1.01 in 0--50\% centrality, and close to unity above 25\%. The enhanced $v_3$ ratio is therefore a final-state effect: the weaker viscous damping in the larger Ne$+$Ne system favors the higher harmonic $v_3$ more than $v_2$, and this system-size dependence appears to be too strong in our model.

Then we further compute the transverse momentum dependence of anisotropic flow in \cref{fig:vn-pT}, where $v_2(p_T)$, $v_3(p_T)$ and $v_4(p_T)$ for charged hadrons in the $0$--$5\%$ most central O$+$O and Ne$+$Ne collisions are plotted against ATLAS data~\cite{ATLAS:2025nnt}. 
All harmonics rise monotonically with $p_T$ over the plotted range. The model describes the ATLAS data remarkably well: for $0.6<p_T<1.7$ GeV, $v_2(p_T)$ agrees with the data within $5\%$, and $v_3(p_T)$ and $v_4(p_T)$ within $10\%$. In this most-central bin, $v_2(p_T)$ in Ne$+$Ne lies about $8$--$10\%$ above O$+$O across the full $p_T$ range, in agreement with the measured enhancement, while the $v_3(p_T)$ curves for the two systems are essentially indistinguishable. This is consistent with the Ne/O ratios of the integrated flow in \cref{fig:vn}, where the $v_2$ ratio reaches about $1.1$ and the $v_3$ ratio is close to unity in the most central collisions.

\cref{fig:vn-eta} shows $v_2(\eta)$, $v_3(\eta)$ and $v_4(\eta)$ for O$+$O and Ne$+$Ne collisions in five centrality classes. In every panel, all harmonics peak at midrapidity and decrease almost linearly toward forward rapidities. The slope of this decrease, relative to the midrapidity value, is larger for higher harmonics and becomes mildly steeper from central to peripheral collisions, consistent with the stronger viscous damping of higher harmonics in the more dilute medium at forward rapidities~\cite{Alver:2010dn}.
Remarkably, the shape of $v_n(\eta)$ is nearly identical in the two systems, and the difference between Ne$+$Ne and O$+$O at midrapidity seen in \cref{fig:vn} persists over the whole $\eta$ range: $v_2$ is enhanced in Ne$+$Ne mainly in the most central collisions, while the difference in $v_3$ grows toward peripheral collisions. Hence, the system size and the nuclear structure affect the overall magnitude of $v_n$, but hardly the shape of $v_n(\eta)$.

\begin{figure*}
    \centering
    \includegraphics[width=\linewidth]{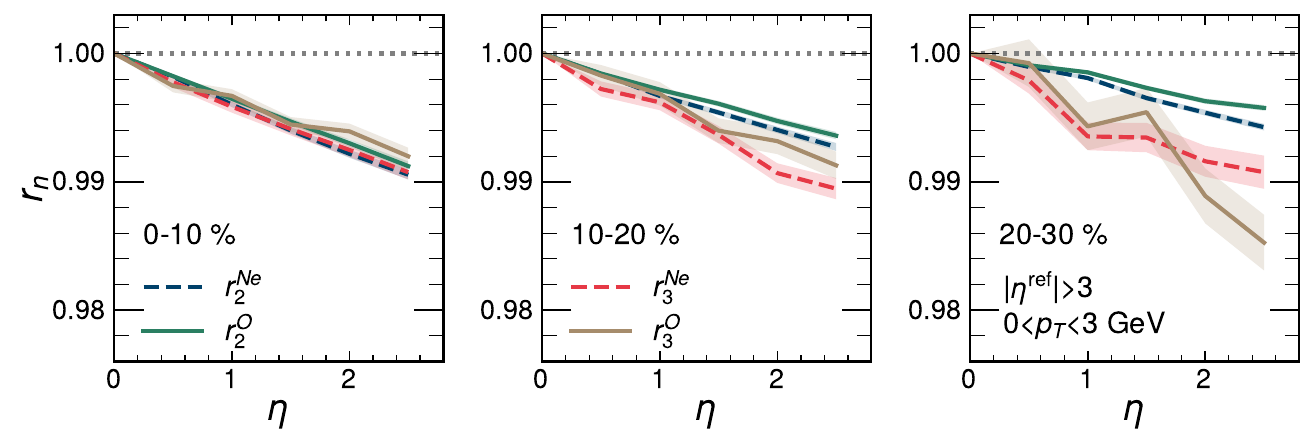}
    \caption{Longitudinal decorrelations, $r_2(\eta)$ and $r_3(\eta)$, in O+O and Ne+Ne collisions at $\sqrt{s_{NN}}=$ 5.36 TeV for 3 centrality bins.}
    \label{fig:rn}
\end{figure*}

\subsection{Longitudinal decorrelation}
\begin{figure}[h]
    \centering
    \includegraphics[width=\linewidth]{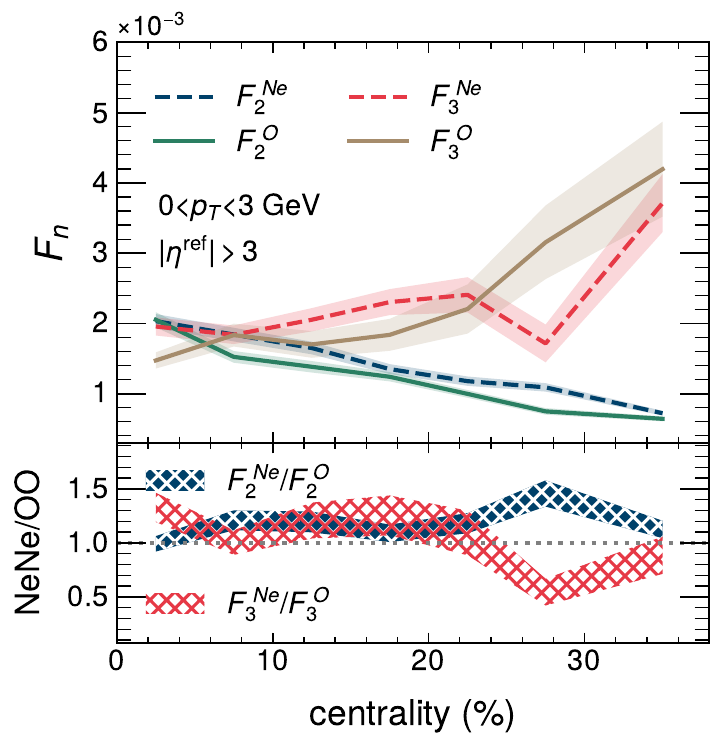}
    \caption{
    Upper panel: Slope parameters $F_n$ extracted from the flow decorrelation functions $r_n(\eta)$ for n=2 and 3 as a function of centrality in O+O and Ne+Ne collisions at $\sqrt{s_{NN}}=$5.36 TeV.
    Lower panel: Ratio of the corresponding slope parameters, $F_n^{\mathrm{Ne}}/F_n^{\mathrm{O}}$, as a function of centrality.
    }
    \label{fig:Fn}
\end{figure}
In order to further investigate the longitudinal dynamics in light-ion collisions, we study the longitudinal decorrelation effect in this section.
We follow the standard procedure, where the longitudinal decorrelation is quantified by the observable $r_n$~\cite{CMS:2015xmx,ATLAS:2017rij}. Here, we symmetrize the correlators with respect to the two beam directions before taking the ratio, following the prescription used by ATLAS~\cite{ATLAS:2017rij}, which significantly reduces statistical fluctuations and stabilizes the results.
\begin{equation}
\begin{aligned}
r_n\left(\eta\right)
&\equiv
\frac{
V_{n\Delta}\left(-\eta,\ \eta^{\rm ref}\right)
+
V_{n\Delta}\left(\ \eta,-\eta^{\rm ref}\right)}
{
V_{n\Delta}\left(\ \eta,\ \eta^{\rm ref}\right)
+
V_{n\Delta}\left(-\eta,-\eta^{\rm ref}\right)},
\label{eq:rn}
\end{aligned}
\end{equation}
where the correlator $V_{n\Delta}$ is defined as 
\begin{align}
&V_{n\Delta}\left(\eta_1,\eta_2\right)
\equiv
\operatorname{Re}
\left\langle
Q_n(\eta_1)Q_n^*(\eta_2)
\right\rangle,
\\
&Q_n(\eta)
=
q_n(\eta)e^{in\Phi_n(\eta)}
=
\frac{1}{N(\eta)}
\sum_{i=1}^{N(\eta)}e^{in\phi_i}.
\label{eq:flow_vector_rn}
\end{align}
The pseudorapidity of interest is denoted by $\eta>0$, while $\pm\eta^{\rm ref}$ denote the forward and backward reference regions, respectively.  Intuitively, a deviation of $r_n$ from unity signals a loss of correlation between the flow vectors at $\eta$ and $-\eta$. In this work, the reference particles are taken from $|\eta^{\rm ref}|>3$, and both the particles of interest and the reference particles are taken from $0<p_T<3$ GeV.

\cref{fig:rn} shows $r_2(\eta)$ and $r_3(\eta)$ for O$+$O and Ne$+$Ne in three centrality bins, $0$--$10\%$, $10$--$20\%$ and $20$--$30\%$. In all bins, both $r_2$ and $r_3$ start at unity at midrapidity and decrease with $|\eta|$, reaching about $0.985$--$0.995$ at $\eta=2.5$. For $r_2$, the decorrelation becomes weaker from central to more peripheral collisions, as the elliptic flow is increasingly driven by the average overlap geometry, which is less sensitive to longitudinal fluctuations. In contrast, $r_3$ shows no clear centrality dependence, and decorrelates faster than $r_2$ except in the $0$--$10\%$ bin, where the two are comparable. Between the two systems, $r_2$ decorrelates slightly more strongly in Ne$+$Ne than in O$+$O, with the difference growing toward peripheral collisions, while for $r_3$ no systematic system dependence is seen within uncertainties.

Since $r_n$ decreases approximately linearly with pseudorapidity around midrapidity, we further quantify the strength of the longitudinal decorrelation using the slope parameter $F_n$~\cite{ATLAS:2017rij,Wu:2018cpc},

\begin{equation}
r_n\left(\eta\right)
\simeq
1-2F_n \eta.
\label{eq:rn_linear}
\end{equation}
Following the $\eta$-weighted procedure used in Refs.~\cite{ATLAS:2017rij,Wu:2018cpc}, the slope parameter is extracted as
\begin{equation}
F_n
=
\frac{
\displaystyle\sum_i
\left[1-r_n\left(\eta_i\right)\right]\eta_i}
{
\displaystyle2\sum_i\eta_i^2}.
\label{eq:Fn_eta}
\end{equation}
In the present analysis, the sum is performed over the pseudorapidity range $0<\eta_i<3$, while the reference particles are selected from $|\eta^{\rm ref}|>3$. A larger value of $F_n$ therefore corresponds to a stronger longitudinal decorrelation.

\cref{fig:Fn} shows $F_2$ and $F_3$ as a function of centrality (upper panel) and their Ne/O ratio (lower panel). $F_2$ is largest in central collisions and decreases monotonically toward peripheral centralities, with Ne$+$Ne slightly above O$+$O except in the most central bin. $F_3$ shows the opposite centrality dependence, growing by a factor of two to three from central to the most peripheral bin shown, with Ne$+$Ne above O$+$O in central and mid-central collisions and the two crossing around $25\%$ centrality. 
Correspondingly, the $F_2^{\rm Ne}/F_2^{\rm O}$ ratio is close to unity in the most central bin and stays moderately above unity ($\approx1.1$--$1.2$) in non-central collisions. 
This enhancement, including its centrality dependence, is already present in the decorrelation of the initial eccentricity $\varepsilon_2(\eta_s)$, for which the Ne$+$Ne/O$+$O ratio of the slope is also close to unity in the most central bin and $\approx1.1$--$1.2$ in non-central collisions. It may be attributed to the deformed shape of $^{20}$Ne: in body-to-body collisions, the two bowling-pin-shaped nuclei lie in the transverse plane with different orientations, which can produce differently oriented elliptic geometries at forward and backward rapidities, and thus a stronger decorrelation of $v_2$. In contrast, the $F_3^{\rm Ne}/F_3^{\rm O}$ ratio is above unity in central and mid-central collisions and drops below unity in the most peripheral bins, where the statistical uncertainties of $F_3$ are large. The latter may be attributed to the larger number of participants in Ne$+$Ne collisions, which reduces the forward-backward fluctuations of the initial triangularity and hence its decorrelation.

The decorrelation results in \cref{fig:rn,fig:Fn} (see also Ref.~\cite{Mehrabpour:2025rzt}) should, however, be taken with a grain of salt. In \Dipper{}, the initial profile is built from both gluon production and quark stopping, and both the shape and the relative weight of the two components change with rapidity. Since $r_n(\eta)$ correlates the gluon-dominated midrapidity region with the more forward reference region, where quarks are more important, it may miss dynamics if quark-induced fluctuations are not included~\cite{Garcia-Montero:2025bpn}. This is likely to matter even more in O$+$O and Ne$+$Ne collisions, since the relative weight of the quark contribution grows in more dilute systems, as pointed out in Ref.~\cite{Garcia-Montero:2023opu} for peripheral collisions. A more realistic treatment of the quark sector, in particular event-by-event valence and sea-quark fluctuations, is left for future work.

\section{Summary and Outlook}
\label{sec:summary}

In this work, we employ the multistage framework MoViSH, which consists of \Dipper, free streaming, CLVisc and SMASH, to study O$+$O and Ne$+$Ne collisions at $\sqrt{s_{\rm NN}}=5.36$~TeV.
At midrapidity, the model gives an overall good description of the measured multiplicity, mean transverse momentum and anisotropic flow, including the $p_T$-differential harmonics and the enhancement of the Ne/O ratio of $v_2$ in central collisions, although the centrality dependence toward peripheral collisions still needs improvement.

Beyond the midrapidity region, the model captures the measured pseudorapidity dependence of both the charged-particle density and the mean transverse momentum. The anisotropic flow coefficients $v_n(\eta)$ have nearly the same shape in the two systems, so that the Ne$+$Ne/O$+$O differences found at midrapidity persist over the whole pseudorapidity range. This means that in our work, transverse geometry, and hence nuclear structure, sets the magnitude of $v_n$. The rapidity structure is then set by the $x$-dependence on the uGDFs, which functionally set the energy and charge deposition in the initial instant. For the rapidity-odd directed flow, we predict a larger signal in Ne$+$Ne than in O$+$O collisions at forward rapidities, pointing to a system-size dependence of $v_1$ even between these two light systems. Finally, the decorrelation slopes $F_2$ and $F_3$ show opposite centrality dependences, and $F_2$ is larger in Ne$+$Ne than in O$+$O collisions in non-central events, which may be related to the deformed shape of $^{20}$Ne. We hope these predictions will inspire future measurements of the longitudinal structure in light-ion collisions.

The present results were obtained with a minimal set of tuned parameters: $K_g$ was fixed by a single multiplicity point in 5--10\% O$+$O collisions, and the transport coefficients were adjusted within the 90\% credible interval of the multisystem Bayesian analysis of Ref.~\cite{JETSCAPE:2020mzn}. The quality of the description achieved in this way makes a dedicated Bayesian calibration for light ions a natural next step. Constraining $K_g$, the viscosities and the pre-equilibrium parameters simultaneously with midrapidity and longitudinal observables in O$+$O and Ne$+$Ne collisions, along the lines of Refs.~\cite{JETSCAPE:2020mzn,Nijs:2020roc}, would sharpen the predictions further and provide a quantitative estimate of the theoretical uncertainties. Extending such an analysis to larger systems would also reveal how $K_g$ depends on the system size. The inclusion of the recent anisotropic gradient corrections to the \Dipper{} initial energy-momentum tensor~\cite{Garcia-Montero:2026dno}, could also shed light into the interplay of the initial state parameters and the transport coefficients. 

Furthermore, the uGDFs chosen as input to the initial state are naturally model dependent, and we expect that choices and assumptions impact the resulting longitudinal structure of the QGP, quantitatively. For example, in the IP-Sat dipole used here, the $x$ dependence enters through the gluon distribution and factorizes from the nuclear thickness, so that the energy deposition at different rapidities is controlled by the same transverse geometry. On the other hand small-$x$ evolution with the Balitsky-Kovchegov equation~\cite{Balitsky:1995ub,Kovchegov:1999yj,Balitsky:2006wa} breaks this factorization and correlates the longitudinal and transverse profiles. Since such evolution effects have been found to be most pronounced in small systems at high energies~\cite{Mantysaari:2025tcg}, O$+$O and Ne$+$Ne collisions are a natural testing ground for implementing them in \Dipper.

Finally, electromagnetic probes offer a unique window into the early stages of light-ion collisions~\cite{Paquet:2023vkq}, which at present carry the largest theoretical uncertainty in their modelling. Since photons and dileptons escape the medium without rescattering, they are sensitive to the entire space-time history of the collision, including the pre-equilibrium stage~\cite{Garcia-Montero:2023lrd}. In O$+$O and Ne$+$Ne collisions this stage makes up a larger fraction of the total evolution, so we expect its relative contribution to the electromagnetic yields to be enhanced compared to large systems. While the yields have been shown to be largely insensitive to the details of the thermalization process~\cite{Garcia-Montero:2024lbl,Wu:2024pba}, more differential observables retain this information: the polarization of thermal dileptons gives access to the pressure anisotropy of the early plasma~\cite{Coquet:2023wjk}, and direct-photon Hanbury-Brown-Twiss correlations, particularly in the longitudinal direction, can discriminate between early and late emission sources~\cite{Garcia-Montero:2019kjk}. Extending the present framework to electromagnetic emission would allow us to use these probes to constrain the thermalization and lifetime of the medium created in light-ion collisions, complementing the hadronic longitudinal observables discussed here.

\section*{ACKNOWLEDGEMENTS}
The authors would like to thank Baochi Fu, S\"oren Schlichting, Xiang-Yu Wu, Samuel Belin, and Alexian Lejeune for interesting discussions.
We acknowledge the use of Claude (Anthropic) for assistance with code development and language editing.
This work is supported by the Deutsche Forschungsgemeinschaft (DFG, German Research Foundation) through the CRC-TR 211 ``Strong-interaction matter under extreme conditions'' Project No. 315477589--TRR 211. OGM is supported by the European Research Council under project ERC-2018-ADG-835105 YoctoLHC, and by Maria de Maeztu excellence unit grant CEX2023-001318-M. 
J.Z. is also supported in part by China Scholarship Council (CSC) under Grant No. 202306770009.
The authors gratefully acknowledge the computing time made available to them on the high-performance computer Noctua 2 at the NHR Center Paderborn Center for Parallel Computing (PC2). This center is jointly supported by the Federal Ministry of Research, Technology and Space and the state governments participating in the National High-Performance Computing (NHR) joint funding program (\url{https://www.nhr-verein.de/en/our-partners}).
Part of the computations in this work were performed on the GPU cluster at Bielefeld University.

\appendix

\section{Multiplicity}\label{multiplicity}
\begin{figure*}
    \centering
    \includegraphics[width=.8\linewidth]{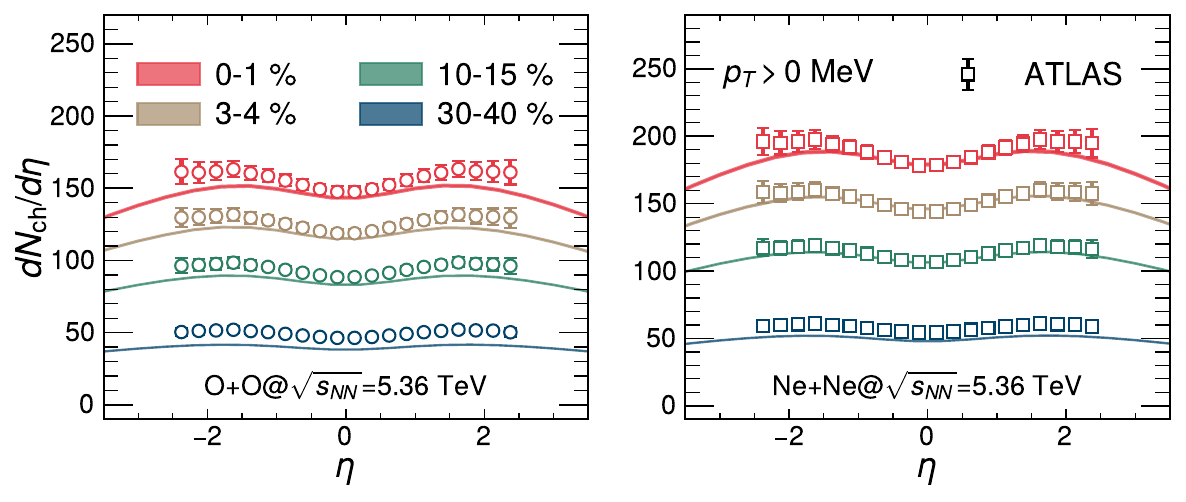}
    \caption{Pseudorapidity distribution of charged particle density, $dN_{\rm ch}/d\eta$, in O$+$O and Ne$+$Ne collisions at $\sqrt{s_{NN}}=5.36$ TeV. Theoretical results are compared to ATLAS measurements.}
    \label{fig:dNdEta_ATLAS_extrapolated}
\end{figure*}

Comparisons with the ATLAS data are presented in the main text,  \cref{fig:dNdEta_ATLAS}, for the fiducial cut $p_T>0.27$ GeV, and reproduce the pseudorapidity dependence well. On the other hand,  \cref{fig:dNdEta_ATLAS_extrapolated}, presents the results without $p_T$ cuts, where the model underestimates the O$+$O data by about 5\% at midrapidity and shows a slightly worse pseudorapidity trend. 
This is because $K_g$ is calibrated to the multiplicity with $0.27<p_T<5$ GeV in 5--10\% O$+$O collisions, a range better suited to a hydrodynamic description, so that the deficit of the model below $p_T=0.27$ GeV directly lowers the multiplicity without $p_T$ cuts.
In Ne$+$Ne collisions, this deficit compensates for the overestimate seen with $0.27<p_T<5$ GeV.
We find a fair agreement with the data, reproducing the location of the forward and backward rapidity maxima around $|\eta|\approx1.5$--$2$. In central collisions, the largest disparity appears toward the edge of the acceptance, $|\eta|\approx2.4$, where the hybrid model underestimates the yield by about 5--10\%.
This suggests that the remaining discrepancy originates predominantly from the very low $p_T$ region below $0.27$ GeV.

Due to the excellent agreement found in Ref. \cite{Garcia-Montero:2025bpn}, we believe this  is a system size effect, an effect which manifests along the beam axis for smaller systems. Due to the infrared nature of the enhancement, we point to the gradient expansion formulas found in Ref.~\cite{Garcia-Montero:2026dno} mentioned in the outlook as a possible source of correction in the forward and backward regions. Such corrections enlarge the energy deposition domains. Particularly, this is true for the  behavior of the initial proxy entropy $[\tau e ]^{2/3}_0$, for which the addition of such gradients will lead to a redistribution of entropy along the rapidity towards $|\eta_s|>0$. 
We contrast such mechanism to the traditional enhancement ideas, such as chiral dynamics \cite{Florio:2025lvu} or a thermal width enhancement \cite{Coc:2026xfe}, among other ideas behind the \textit{soft-pion} puzzle~\cite{Devetak:2019lsk},  due to the short lived and less dense nature of this system.

\bibliography{References}

\end{document}